\documentclass[11pt]{article}

\usepackage[preprint]{acl}

\usepackage{times}
\usepackage{latexsym}
\usepackage{booktabs}
\usepackage{siunitx}
\usepackage{amssymb}
\usepackage[T1]{fontenc}
\usepackage[utf8]{inputenc}
\usepackage{microtype}
\usepackage{inconsolata}
\usepackage{graphicx}
\usepackage{pifont}
\usepackage[dvipsnames]{xcolor} 

\newcommand{\correct}{$\color{ForestGreen}{\checkmark}$}
\newcommand{\incorrect}{\color{BrickRed}{\ding{55}}}

\newcommand{\ds}[1]{{\color{purple}\bf[DS: #1]}}
\renewcommand{\ds}[1]{}

\title{Sentence Filtering for Adaptive Retrieval-Augmented Generation in Multi-Hop Question Answering}

\author{Omala Koralage \\
  School of Computing Technologies \\
  RMIT University \\
  Naarm / Melbourne, Australia \\
  \resizebox{\columnwidth}{!}{\texttt{omala.vishmini.koralage@student.rmit.edu.au}} \\\And
  Damiano Spina \\
  School of Computing Technologies \\
  RMIT University \\
  Naarm / Melbourne, Australia \\
  \texttt{damiano.spina@rmit.edu.au} \\}

\newcounter{gq}
\begin{document}
\maketitle

\begin{abstract}
Adaptive Retrieval-Augmented Generation (RAG) systems such as Self-aware Knowledge Retrieval (SeaKR) typically retrieve passages iteratively based on the Large Language Model (LLM)'s internal uncertainty, but use the full retrieved passages as external context without filtering irrelevant content which can reduce answer generation quality. In this work, we examine how sentence-level filtering methods applied to retrieved passages affect answer generation in uncertainty-based adaptive RAG for multi-hop question answering. We compare two filtering approaches: within-passage sentence filtering (WPSF), which filters sentences within each retrieved passage independently and passes all filtered passages to the LLM, and cross-passage sentence filtering (CPSF), which selects the most relevant sentences globally across all retrieved passages and passes a single fused passage to the LLM. Preliminary results on the HotpotQA and 2WikiMultiHopQA multi-hop question answering datasets show that WPSF is significantly more effective than CPSF, yet neither differs significantly from the unfiltered baseline (SeaKR). A qualitative analysis indicates that the results depend largely on how filtering is integrated into SeaKR: the filtered text is not kept for later reasoning steps, which leads to repeated searches and early stops, and CPSF, by selecting a fixed number of sentences across all passages, can leave out the sentence needed for the answer.


\end{abstract}

\section{Introduction}
Large language models (LLMs) can generate answers that have no factual basis, a behavior known as hallucination~\cite{klesel2025rag}. Retrieval-augmented generation (RAG) reduces this risk by retrieving documents or passages from an external knowledge source and providing them to the model when it generates an answer~\cite{lewis2020retrieval, klesel2025rag}. Complex questions such as multi-hop questions remain challenging for RAG, because when answering them the model must retrieve and reason over several pieces of supporting evidence rather than a single
passage~\cite{tang2024multihoprag, zhuang-etal-2024-efficientrag}.

\noindent Multi-hop questions cannot usually be answered by retrieving once with the question alone. What the model needs to look up often depends on what it has already worked out~\cite{trivedi2023interleaving}. For this reason,
iterative and adaptive RAG methods retrieve several times while the model reasons, collecting evidence step by
step~\cite{trivedi2023interleaving, jiang-etal-2023-active, su2024dragin}. These methods mainly differ in how they decide when to retrieve. Adaptive-RAG~\cite{jeong-etal-2024-adaptive} chooses a strategy based on how complex the question is, and Amber~\cite{qin-etal-2025-towards} uses the knowledge gathered in earlier steps. SeaKR~\cite{yao-etal-2025-seakr} takes a different approach and retrieves only when the model itself is uncertain, which it measures from the model's internal states.

\noindent In most of these systems, the retrieved passages are simply added to the model's input~\cite{ram-etal-2023-context}, and irrelevant or repeated text in them can mislead the model~\cite{hwang-etal-2024-dslr, yao-etal-2025-paretorag}. To address this, several studies filter retrieved content before it reaches the model. Some filter whole passages, for example by having several LLM agents score each passage~\cite{chang-etal-2025-main} or by estimating how much useful information it contains~\cite{yan2026ikf}. Others filter at the sentence level, splitting each passage into sentences and keeping only those relevant to the question~\cite{hwang-etal-2024-dslr, yao-etal-2025-paretorag}, and some combine document- and sentence-level filtering~\cite{Masoumi2026, choi-etal-2024-multi}. These methods are designed for static RAG, where passages are retrieved once for the question. Only a few studies filter content in multi-step RAG, for example by topic~\cite{rezaei2024atragadaptiveragmodel} or with a fine-tuned LLM~\cite{qin-etal-2025-towards}, and uncertainty-based adaptive RAG methods such as SeaKR still give the model each retrieved passage in full.

\noindent In this work, we apply sentence-level filtering to passages retrieved adaptively for multi-hop questions. We integrate two filtering methods into SeaKR. Within-passage sentence filtering (WPSF) selects the relevant sentences within each retrieved passage, and cross-passage sentence filtering (CPSF) selects the most relevant sentences across all passages retrieved at a given step. Comparing the two shows whether sentences are better selected within each passage or across passages. We evaluate both methods on HotpotQA and 2WikiMultiHopQA. Neither method differs significantly from the unfiltered baseline, but WPSF is significantly more effective than CPSF, suggesting that selecting sentences within each passage is preferable.

\section{Related Work}

\subsection{Retrieval-Augmented Generation}
Retrieval-Augmented Generation (RAG) was introduced by \citet{lewis2020retrieval} as a method to extend large language models with external knowledge at inference time, improving factual accuracy, and reducing hallucinations by retrieving relevant passages and prepend them on the model input. This retrieve-then-read pipeline demonstrated strong performance on open-domain QA tasks without requiring the model to memorize all knowledge in its parameters. Ram et al. \cite{ram-etal-2023-context} further showed that retrieval can be performed at fixed token intervals during generation without modifying the LM architecture, demonstrating that even rule-based periodic retrieval using standard retrievers improves the language model perplexity and QA accuracy across model sizes. However, these approaches retrieve a fixed number of passages regardless of whether retrieval is actually needed, and a single or fixed retrieval step is insufficient for tasks that require multiple reasoning steps over different pieces of evidence.

\subsection{Adaptive and Iterative Retrieval}
To address the limitations of fixed retrieval, dynamic and iterative retrieval methods have been proposed that decide when and what to retrieve based on the generation context. IRCoT \cite{trivedi2023interleaving} interleaves retrieval with chain-of-thought reasoning, using each generated reasoning sentence as a retrieval query and accumulating retrieved passages to guide subsequent steps, substantially improving multi-hop QA over one-step retrieve-and-read baselines. FLARE \cite{jiang-etal-2023-active} takes a confidence-based approach, monitoring token-level probabilities during generation and triggering retrieval only when the model produces low-confidence tokens, avoiding unnecessary retrieval when the model is already certain. DRAGIN \cite{su2024dragin} extends this by considering the LLM's information needs across the entire generation context rather than only the most recent sentence, identifying retrieval triggers and query terms from the full context to more precisely address what the model actually needs. DRAD \cite{su2024drad} focuses on entity-level hallucination, detecting when named entity probabilities or entropy indicate potential factual errors and retrieving targeted context at those points to correct generation before it continues. SELF-RAG \cite{asai2024selfrag} takes a training-based approach, fine-tuning a single LM to adaptively retrieve passages on demand and reflect on both retrieved passages and its own outputs using special reflection tokens, enabling controllable inference without a fixed retrieval schedule. RA-ISF \cite{liu-etal-2024-ra} further combines iterative task decomposition with self-feedback, breaking complex questions into sub-tasks and refining retrieval across iterations to reduce the impact of irrelevant retrieved content on model performance.

\subsection{Document Filtering and Refinement in RAG}
A key challenge in RAG systems is that retrieved documents often contain irrelevant or noisy content that degrades generation quality. Several approaches have been proposed to address this through document filtering and refinement at different levels of granularity.

\noindent\citet{hwang-etal-2024-dslr} propose DSLR, which decomposes retrieved passages into individual sentences, scores and filters out irrelevant ones, and reconstructs them back into coherent passages. However, this approach is applied only within a standard RAG setting.
Similarly, \citet{yao-etal-2025-paretorag} propose ParetoRAG, which applies the Pareto principle to identify and retain the most informative sentences from retrieved passages while discarding less relevant ones. This reduces token usage by up to 60\% while maintaining answer quality. However, like DSLR, ParetoRAG is designed for standard single-step RAG and does not address the challenges of multi-hop reasoning.
Multi-granular approaches span both standard and adaptive settings. 
\citet{Masoumi2026} propose MG-CRAG, which extends corrective RAG by applying two sequential evaluators: a passage-level scorer that discards globally irrelevant documents, followed by a sentence-level scorer that removes noisy sentences within retained passages. This hierarchical refinement is applied within a standard RAG setting and does not address multi-hop reasoning. 
\citet{choi-etal-2024-multi} propose MGFiD, which integrates multi-granular filtering into the Fusion-in-Decoder architecture through multi-task learning  jointly training a passage re-ranker and a sentence classifier, then aggregating retained evidence sentences into an anchor vector that guides decoding. This filtering is applied in standard open-domain QA and does not extend to adaptive or multi-hop settings.

\noindent Table~\ref{tab:approaches} compares these approaches with the methods studied in this work. Adaptive retrieval methods do not filter the retrieved content, and filtering methods are applied only in single-step retrieval. WPSF and CPSF combine both.

\begin{table*}[t]
\centering
\resizebox{\textwidth}{!}{
\begin{tabular}{lcccc}
\toprule
\textbf{Approach} & \textbf{Post-Retrieval Filtering} & \textbf{Multi-Step Retrieval} & \textbf{Adaptive Retrieval} & \textbf{Uncertainty-Based} \\
\midrule
IRCoT~\cite{trivedi2023interleaving}      &            & \checkmark &            &            \\
FLARE~\cite{jiang-etal-2023-active}       &            & \checkmark & \checkmark & \checkmark \\
DRAGIN~\cite{su2024dragin}                &            & \checkmark & \checkmark & \checkmark \\
SeaKR~\cite{yao-etal-2025-seakr}          &            & \checkmark & \checkmark & \checkmark \\
\midrule
DSLR~\cite{hwang-etal-2024-dslr}          & \checkmark &            &            &            \\
ParetoRAG~\cite{yao-etal-2025-paretorag}  & \checkmark &            &            &            \\
MG-CRAG~\cite{Masoumi2026}                & \checkmark &            &            &            \\
MGFiD~\cite{choi-etal-2024-multi}         & \checkmark &            &            &            \\
\midrule
WPSF (ours)                               & \checkmark & \checkmark & \checkmark & \checkmark \\
CPSF (ours)                               & \checkmark & \checkmark & \checkmark & \checkmark \\
\bottomrule
\end{tabular}
}
\caption{Comparison of adaptive retrieval and post-retrieval filtering
approaches. WPSF and CPSF apply post-retrieval filtering within
uncertainty-based adaptive retrieval.}
\label{tab:approaches}
\end{table*}

\section{Approach}

\subsection{Proposed Dynamic RAG Architecture}

\begin{figure*}[t]
    \centering
    \includegraphics[width=\textwidth]{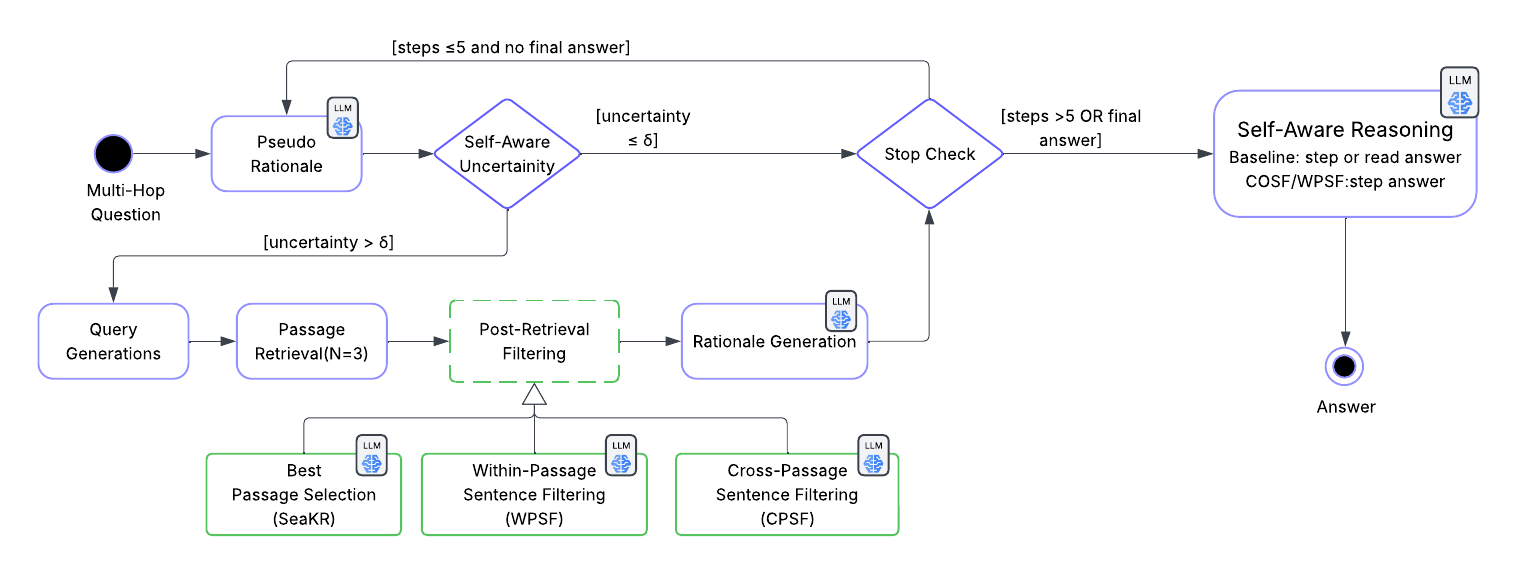}
    \caption{Overview of the dynamic RAG architecture.}
    \label{fig:architecture}
\end{figure*}

\citet{yao-etal-2025-seakr} propose SeaKR (Self-aware Knowledge Retrieval), which extracts self-aware uncertainty from the internal states of the LLM specifically the Gram determinant of intermediate layer representations to determine when retrieval is necessary. At each reasoning step, if the model's uncertainty exceeds a threshold, SeaKR triggers retrieval and re-ranks retrieved passages using the same uncertainty signal to select the most informative passage, avoiding unnecessary retrievals when the model is already confident. SeaKR is evaluated on both complex multi-hop QA datasets (2WikiMultiHopQA, 
HotpotQA, IIRC) and simple QA datasets (NQ, TriviaQA, SQuAD), outperforming existing adaptive RAG baselines. We adopt SeaKR as our baseline as it provides a principled, training-free adaptive retrieval mechanism grounded in the model's internal uncertainty, making it a strong and reproducible foundation for evaluating the effect of document filtering independently of retrieval decisions.
\subsection{Within-Passage Sentence Filtering (WPSF)}
We apply two sentence-level filtering approaches to the passages adaptively retrieved by SeaKR. In the within-passage filtering approach, each retrieved passage is split into individual sentences, and each sentence is scored by computing the cosine similarity between its embedding and the embedding of the current question. Sentences whose similarity score falls below a threshold $T$ are discarded, and the remaining sentences are reconstructed into a filtered passage that is  passed to the LLM for reasoning. This ensures that only sentences directly relevant to the current question are retained within each retrieved passage, reducing noise in the generation context without modifying the retrieval process itself.
\subsection{Cross-Passage Sentence Filtering (CPSF)}
The second approach, cross-passage fusion, extends filtering beyond individual passages by operating across all passages retrieved at a given reasoning step. All sentences from all retrieved passages are pooled together, and each sentence is scored by computing the cosine similarity between its embedding and the embedding of the current question. The top-$K$ highest-scoring sentences are selected from this pooled set and concatenated into a single fused context that is passed to the LLM for reasoning.

\section{Experimental Setup}

We now describe our experimental setup, including the datasets and evaluation metrics (Section~\ref{sec:datasets}) and the implementation details (Section~\ref{sec:implementation}).

\subsection{Datasets and Metrics}
\label{sec:datasets}

\noindent \paragraph*{Datasets.} We evaluate on two multi-hop question answering development datasets.\footnote{For this is ongoing work, we opted to use the dev sets in both datasets, and left the test splits for the final experiments.} \textbf{HotpotQA} \cite{yang-etal-2018-hotpotqa} consists of 7,405 questions that require reasoning over multiple Wikipedia paragraphs, including bridge and comparison question types. \textbf{2WikiMultiHopQA} \cite{ho-etal-2020-constructing} consists of 12,576  questions constructed to require reasoning across two Wikipedia articles, covering five question types designed to probe multi-hop reasoning capabilities.
\noindent For both datasets, we use the few-shot prompts in SeaKR's implementation, which follow \citet{trivedi2023interleaving}: each example question is answered with step-by-step reasoning ending in ``So the answer is'', and the LLM follows this format to generate its reasoning steps and final answer. The prompt template and example demonstrations are given in Appendix~\ref{app:prompt}.

\noindent \paragraph*{Evaluation Metrics.} We evaluate using\citet{yao-etal-2025-seakr}'s implementation of Exact Match (EM) and token-level F1 score. EM measures whether the predicted answer string exactly matches the gold answer, and F1 measures token-level overlap between the predicted and gold answer strings.

\noindent \paragraph*{Statistical Tests.} We used Student's paired t-test with significance level $\alpha=0.05$ and Bonferroni correction for multiple comparisons.

\subsection{Implementation Details}
\label{sec:implementation}

We used \citet{yao-etal-2025-seakr}'s implementation of
SeaKR\footnote{\url{https://github.com/THU-KEG/SeaKR}} with LLaMA-2-Chat with 7 billion parameters as the backbone LLM, Elasticsearch's
implementation of Okapi BM25~\cite{robertson-1994-okapi} as the retrieval model, and the English Wikipedia dump from December 2018 as the external knowledge source, as in the original SeaKR configuration. The number of retrieved passages per step is set to $N=3$, the self-aware uncertainty threshold is set to $\delta = -6.0$, and the eigen-score uncertainty estimation is adopted as-is from the original SeaKR paper. \citet{yao-etal-2025-seakr} run SeaKR with up to seven reasoning steps and five retrieved documents per question in their released code, whereas we use up to five reasoning steps and three retrieved documents. The model, retriever, $N$, $\delta$ and these limits are the same for all three conditions.

\noindent All three conditions follow the pipeline in Figure~\ref{fig:architecture}. At each reasoning step, the LLM first generates the next reasoning step without retrieval, a \emph{pseudo rationale}. If its self-aware uncertainty is at most $\delta$, it is kept as the next rationale. Otherwise, a search query is generated from the pseudo rationale, $N$ passages are retrieved, the passages are processed by the condition-specific method described below, and the LLM generates the rationale from the processed text. As in SeaKR, reasoning stops when the LLM states the final answer (``So the answer is'') or when the maximum number of reasoning steps is reached. The final answer is then produced by self-aware reasoning, which differs between the conditions.

\noindent \paragraph*{SeaKR (Baseline).}
The baseline uses SeaKR's self-aware re-ranking~\cite{yao-etal-2025-seakr}: the LLM generates a
rationale from each of the $N$ retrieved passages separately, and the
passage that leaves the model least uncertain is kept together with its rationale. Kept passages are added to the context of later steps, so evidence accumulates as reasoning proceeds, and retrieval stops once three passages have been kept. In self-aware reasoning, the final answer is produced in two ways: a step answer, generated from the question and the rationales, and a read answer, generated from the question and all kept passages. The answer with the lower uncertainty is returned.

\noindent \paragraph*{WPSF.}
All $N$ retrieved passages are retained. Each passage is split into
sentences, and each sentence is scored by the cosine similarity between the BART embeddings~\cite{lewis-etal-2020-bart} of the sentence and the question. Sentences scoring below $T=0.3$ are discarded, and the remaining sentences of all passages are passed to the LLM together, which generates a single rationale from them. The threshold was set without tuning. The filtered text is used only at the step at which it was retrieved and is not kept for later steps. In self-aware reasoning, only the step answer is generated, and it is returned as the final answer.

\noindent \paragraph*{CPSF.}
The sentences of all $N$ retrieved passages are pooled into a single set. Each sentence is scored in the same way as in WPSF, and the $K=5$
highest-scoring sentences are joined into a single context, from which the LLM generates a single rationale. The value of $K$ was set without tuning. As in WPSF, the filtered text is not kept for later steps, and only the step answer is generated and returned as the final answer.

\section{Results}

\begin{table*}[t]
  \centering
  \sisetup{
  detect-weight=true,
  table-format=1.4*
  }
  \begin{tabular}{lSSSS}
    \toprule
    \textbf{Run} & \multicolumn{2}{c}{\textbf{HotpotQA}} & \multicolumn{2}{c}{\textbf{2WikiMultiHopQA}} \\
    \cmidrule(lr){2-3}\cmidrule(lr){4-5}
    & {\textbf{EM}} & {\textbf{F1}} & {\textbf{EM}} & {\textbf{F1}} \\
    \midrule
    SeaKR~\cite{yao-etal-2025-seakr} & 0.2849 & 0.3987 & 0.2799 & 0.3347 \\
    WPSF & \bfseries 0.2902$^*$ & \bfseries 0.4031$^*$ & \bfseries 0.2840 & \bfseries 0.3417$^*$ \\
    CPSF & 0.2783 & 0.3917 & 0.2784 & 0.3321 \\
    \bottomrule
  \end{tabular}
  \caption{Effectiveness in terms of EM and F1 on the HotpotQA and
  2WikiMultiHopQA dev sets. Bold indicates the highest score per metric.
  $^*$ indicates a statistically significant difference from CPSF.}
  \label{tab:main_results}
\end{table*}

\noindent Table~\ref{tab:main_results} reports EM and F1 scores for all three runs on both datasets. WPSF obtains the highest scores on every metric and dataset. Its advantage over CPSF is statistically significant on HotpotQA for both EM and F1, and on 2WikiMultiHopQA for F1. This suggests that selecting sentences within each passage is more effective than pooling sentences across passages. Compared with the SeaKR baseline (EM~=~0.2799, F1~=~0.3347 on 2WikiMultiHopQA), WPSF scores are higher and CPSF scores are lower on both datasets, but these differences are not statistically significant.

\section{Qualitative Analysis}

We conduct a qualitative analysis on the 2WikiMultiHopQA results. Questions
are grouped into five outcome categories based on which run produced
the correct answer:

\begin{itemize}
    \item \textbf{SeaKR only correct:} answered correctly by  SeaKR
     but incorrectly by both WPSF and CPSF.
    \item \textbf{WPSF only correct:} answered correctly by WPSF but
    incorrectly by both SeaKR and CPSF.
    \item \textbf{CPSF only correct:} answered correctly by CPSF but
    incorrectly by both SeaKR and WPSF.
    \item \textbf{WPSF and CPSF correct, SeaKR wrong:} answered correctly
    by both WPSF and CPSF but incorrectly by SeaKR.
    \item \textbf{All Conditions Incorrect:} answered incorrectly by all
    three runs.
\end{itemize}

\noindent For each category, we examine five questions from the
2WikiMultiHopQA dataset, using the reasoning logs of each run.
The questions and the answers of each run are listed in
Appendix~\ref{app:questions}.

\subsection{Cases Where Only SeaKR Is Correct}
\label{sec:baseline-only}

Table~\ref{tab:group1} lists the questions in this group: four bridge comparisons (Questions~\ref{q:1}, \ref{q:2}, \ref{q:3} and~\ref{q:5}), which need four facts, the person linked to each film and a date for each person, and one comparison (Question~\ref{q:4}), which needs only the dates
of two named people. In this group, the errors of WPSF and CPSF came mainly from how queries are formed and from not keeping retrieved text between steps, not from the filtering itself. Because the query is built from the confident words of the pseudo rationale, an uncertain name is dropped and
the same query can be issued again; without the earlier retrieved text, the model could not change its next step, and reasoning stopped early. Filtering caused errors only in CPSF, whose fixed number of sentences left out the needed sentence. Several errors were shared by all systems: the
search returned films or people with similar names, and cut-off names produced weak queries. These errors all occurred on the bridge comparisons, while gathering the four facts. On the comparison, all three systems reasoned correctly, and WPSF and CPSF failed only when the final answer was
generated again from the rationales. SeaKR was not better informed in these questions; it was correct because it keeps its selected passages and generates a second answer from them, which in some questions recovered the correct answer.

\subsection{Cases Where Only WPSF Is Correct}
\label{sec:wpsf-only}

Table~\ref{tab:group2} lists the questions in this group: three bridge comparisons (Questions~\ref{q:6}, \ref{q:7} and~\ref{q:8}) and two compositional questions (Questions~\ref{q:9} and~\ref{q:10}), which need a
person and then a place linked to that person. On the bridge comparisons, no system found all four facts, and WPSF's correct answers mostly did not follow
from its reasoning: in Questions~\ref{q:6} and~\ref{q:7}, its rationales pointed to the other film, and the final answer, generated again from the rationales, flipped to the correct one. The same step flipped CPSF's reasoning to the wrong film in Question~\ref{q:8}. The other errors on these questions were shared: the search returned a different person with
the same name or a film with a similar title, and dates were compared the wrong way round. On the compositional questions, the difference came from how retrieved text reaches the model. In Question~\ref{q:10}, one retrieved
passage named a different composer; SeaKR, which judges passages one at a time, and CPSF, whose top five sentences included that passage, both followed it, while WPSF, which gives the model all filtered passages together, kept the correct composer. In Question~\ref{q:9}, SeaKR's correct
first guess was uncertain, and its query, built from the confident words only, was reduced to ``buried'' and then drifted to the wrong place. SeaKR's choice between its two final answers returned the wrong one in Questions~\ref{q:6} and~\ref{q:8}, the opposite of what it did in
Section~\ref{sec:baseline-only}.

\subsection{Cases Where Only CPSF Is Correct}
\label{sec:cpsf-only}

Table~\ref{tab:group3} lists the questions in this group: three bridge comparisons (Questions~\ref{q:11}, \ref{q:12} and~\ref{q:13}), which need the director of each film and a death date for each director, and two compositional questions (Questions~\ref{q:14} and~\ref{q:15}), which need a
person and then a country or place linked to that person. The main issue in this group is the early stop seen in Section~\ref{sec:baseline-only}, which ended WPSF's reasoning in four of the five questions. In Questions~\ref{q:11}, \ref{q:12} and~\ref{q:13}, WPSF wrote a rationale
about the other film; its next pseudo rationale guessed a new director for the first film, but because the query keeps only confident words, the guessed name was dropped, the query repeated, and reasoning stopped. On the
bridge comparisons, CPSF's correct answers did not come from better evidence: it never had both directors and both death dates, so they were correct by chance. On the compositional questions, two patterns appeared. In Question~\ref{q:14}, SeaKR and WPSF first guessed ``United Kingdom''
correctly, but the guess was uncertain, so they retrieved a passage stating that the director was born in London, England, and answered ``England'', which exact-match evaluation counts as wrong. In Question~\ref{q:15}, WPSF
stated the husband and his burial place in one rationale and never searched for the place, while CPSF stated only the husband and then searched for his burial place, which is the only case in this group where CPSF reasoned correctly. SeaKR's choice between its two final answers again returned the wrong one in Question~\ref{q:13}.

\subsection{Cases Where WPSF and CPSF Are Correct and SeaKR Is Not}
\label{sec:both-filters}

Table~\ref{tab:group4} lists the questions in this group: four bridge comparisons (Questions~\ref{q:16}, \ref{q:17}, \ref{q:18} and~\ref{q:19}), which need the director of each film and a death date for each director, and one comparison (Question~\ref{q:20}), which needs only the death dates
of two named people. On the bridge comparisons, the main issue is retrieval, not filtering: five of the eight correct directors were not retrieved by any system. The query keeps only the confident words of the pseudo rationale, which can leave it too general; in Question~\ref{q:17},
the query for If I Were Free was reduced to ``Free directed'' and returned a passage about football. Uncertainty estimation also played a part: when the model was confident in a wrong director, as WPSF and CPSF were in Question~\ref{q:19}, it did not search at all. WPSF and CPSF therefore
reached the correct film from wrong directors, either because two errors cancelled out, such as wrong dates compared the wrong way round, or because the final answer named a film without a comparison after CPSF repeated its
query and stopped in Question~\ref{q:16}; these answers were correct by chance. SeaKR reached its limit of three kept passages in four of the five questions, so it could not gather all four facts, and in Questions~\ref{q:17} and~\ref{q:19} its choice between its two final
answers returned the wrong one. On the comparison, SeaKR retrieved both dates and reasoned correctly, but its step answer, generated again from the rationales, named the wrong person and was returned, the same issue as for WPSF and CPSF in Question~\ref{q:4}.

\subsection{Cases Where All Conditions Are Incorrect}
\label{sec:all-incorrect}

Table~\ref{tab:group5} lists the questions in this group: four
compositional questions (Questions~\ref{q:21}, \ref{q:22}, \ref{q:23} and~\ref{q:24}), which need a person and then a date or place linked to that person, and one bridge comparison (Question~\ref{q:25}). The errors are
mostly shared by the three systems and are not caused by filtering. The main issue on the compositional questions is the second fact. The passages retrieved for the person did not contain the date or place, and the model either wrote the person and the fact in the same rationale or was confident
enough not to search, so the fact was never retrieved and came from the model itself. In Question~\ref{q:21}, the next pseudo rationale was empty, the query fell back to the question, repeated, and reasoning stopped in all
three systems, including SeaKR. Query formation also caused errors: in Question~\ref{q:24}, the query lost the film's year and retrieved a passage about a fictional centaur, and in Question~\ref{q:25}, it was reduced to ``born 1970'', after which all three systems compared the dates the wrong way
round. In Question~\ref{q:22}, WPSF and CPSF identified the correct director while SeaKR did not: its query contained its own wrong guess, and choosing one passage at a time kept a passage supporting that guess. The one error specific to filtering is in Question~\ref{q:21}, where CPSF's five sentences included a repeated sentence and a sentence about another person's father, and left out the sentence naming the correct father.

\subsection{Discussion}
\label{sec:analysis-summary}

\noindent Our aim is to understand how sentence filtering behaves when applied inside SeaKR. We therefore keep SeaKR unchanged and focus on the issues that come from the filtering methods and from how they are integrated into SeaKR. For each finding, we describe the change that informs it.

\paragraph{Finding 1: CPSF's fixed number of sentences can leave out the needed sentence.}
In Questions~\ref{q:2}, \ref{q:5} and~\ref{q:21}, the sentence needed for the answer was retrieved but not among CPSF's five, and in Question~\ref{q:10} a misleading sentence was among them. WPSF, which has no fixed limit, kept the needed sentence in the same questions, which is consistent with WPSF being significantly more effective than CPSF. \emph{Next step:}we will tune the number of sentences CPSF keeps on a held-out development set, instead of fixing it at five, and also test choosing it per question.

\paragraph{Finding 2: Repeated sentences take CPSF's places.}
Passages in the corpus overlap, so the same sentence can appear in several retrieved passages. In Section~\ref{sec:baseline-only}, only 20 of the 25
sentences selected by CPSF were distinct, and in Questions~\ref{q:5} and~\ref{q:21} a repeated sentence took a place while the needed sentence was left out. \emph{Next step:} we will remove repeated sentences before CPSF selects its top sentences.

\paragraph{Finding 3: WPSF's threshold removes little text.}
At $T=0.3$, WPSF kept 99 of the 110 sentences we checked, so its input stays close to the unfiltered passages, which may explain why it does not differ significantly from SeaKR. \emph{Next step:} we will tune $T$ in a waiting
set and report how much text each setting removes.

\paragraph{Finding 4: Filtered text is not kept between steps.} In our integration, WPSF and CPSF use the filtered text only at the step where it was retrieved, whereas SeaKR keeps its selected passages for later steps. When a rationale does not resolve the model's uncertainty, the next
pseudo rationale and its query repeat, and reasoning stops early. This happened in Questions~\ref{q:1}, \ref{q:2}, \ref{q:11}, \ref{q:12}, \ref{q:13}, \ref{q:15} and~\ref{q:16}. \emph{Next step:} we will keep the
filtered text from each step for later steps, in the same way SeaKR keeps its passages.

\paragraph{Finding 5: The filtering methods produce only one final answer.} SeaKR generates a second answer from its kept passages and returns the one with lower uncertainty, which recovered the correct answer in Questions~\ref{q:2} and~\ref{q:5}. Our integration uses only the answer generated from the rationales, which in Question~\ref{q:4} contradicted
the correct reasoning. \emph{Next step:} once the filtered text is kept between steps, we will also generate SeaKR's second answer from it, so that the filtering methods use SeaKR's full answer selection.

\section*{Limitations and Future work }

This study has several limitations. First, all experiments use a single backbone LLM and a single retriever, so it is unclear whether the results generalize to LLMs of other sizes and architectures, or to other retrievers.

\noindent Second, the number of sentences kept by CPSF ($k=5$) and the WPSF threshold ($T=0.3$) were fixed and not tuned. Our qualitative analysis shows that, with a fixed number of sentences, CPSF can leave out the sentence it needs, and
that the same sentence can be selected more than once because passages in the corpus overlap. WPSF at $T=0.3$ kept most sentences, so its input stayed close to the unfiltered passages.

\noindent Third, we limited each question to five reasoning steps and three retrieved documents, whereas the released SeaKR code uses seven reasoning steps and five retrieved documents. Many 2WikiMultiHopQA questions compare two entities and need four facts, which may not fit within five reasoning steps. In addition, the baseline reached the three-document limit in 30.9\% of 2WikiMultiHopQA questions, compared with 11.0\% of HotpotQA questions. These lower limits may explain why our 2WikiMultiHopQA baseline scores are lower than those reported by \citet{yao-etal-2025-seakr}.

\noindent Fourth, and most importantly, WPSF and CPSF differ from the baseline in more than the filtering step. The baseline keeps its selected passages for later reasoning steps, whereas WPSF and CPSF use their filtered text only at the step where it was retrieved; as a result, the model can repeat the same
search and stop reasoning early with facts missing. WPSF and CPSF also produce a single final answer, whereas the baseline produces two and returns the one the model is more confident about. Therefore, differences in results between the baseline and the filtering methods may be caused by these other differences, not only by filtering.

\noindent In future work, we plan to evaluate the filtering methods with other LLMs and retrievers, and to tune $k$ and $T$ on a held-out development set before reporting results on a separate test set. We will also use the limits of the
released SeaKR code (seven reasoning steps and five retrieved documents), so that questions needing four facts have enough steps to be answered and our baseline matches the original setting. In addition, we will keep the filtered text for later reasoning steps and generate SeaKR's second answer
from it, so that filtering is the only difference between the baseline and the filtering methods and its effect can be measured directly. The other changes informed by our qualitative analysis are described in
Section~\ref{sec:analysis-summary}.

\section{Conclusion}

In this paper, we investigated post-retrieval sentence filtering as a strategy for improving multi-hop question answering in adaptive RAG. We proposed two filtering methods, WPSF and CPSF, and added them to SeaKR, an adaptive RAG system. We then compared them with SeaKR without filtering on
two benchmark datasets, HotpotQA and 2WikiMultiHopQA. WPSF scored slightly higher than SeaKR and CPSF slightly lower on both datasets, but neither differed significantly from SeaKR; only the difference between WPSF and CPSF was significant. Our qualitative analysis showed that these results depend
less on filtering itself than on how it was integrated into SeaKR: the filtered text was not kept for later reasoning steps, which led to repeated searches and early stops, and CPSF's fixed number of sentences sometimes left out the sentence needed for the answer. Our next step is therefore to
keep the filtered text across reasoning steps, so that the effect of sentence filtering in adaptive RAG can be measured on its own.

\section*{Acknowledgments}

This work was conducted on the unceded lands of the Woi wurrung
and Boon wurrung language groups of the eastern Kulin Nation. We
respectfully acknowledge their Ancestors and Elders, past and present, and
the Traditional Custodians and their Ancestors of the lands and waters
across Australia.
\noindent This research is supported by the Australian Research Council (ARC) Centre of Excellence for Automated Decision-Making and Society (ADM+S, CE200100005) and was undertaken with the assistance of computing resources from the RMIT Advanced Computing Ecosystem (RACE) and the RMIT School of Computing Technologies.

\bibliography{anthology-1,anthology-2,Refbib,custom}


\appendix

\section{Declaration of Use of Generative AI}
\label{sec:appendix}
The authors used generative AI tools to assist with writing and editing this paper. All experimental design, analysis, results, and conclusions are the authors' own.

\section{Prompt Template}
\label{app:prompt}

\begin{figure}[tph]
    \centering
    \includegraphics[width=\columnwidth]{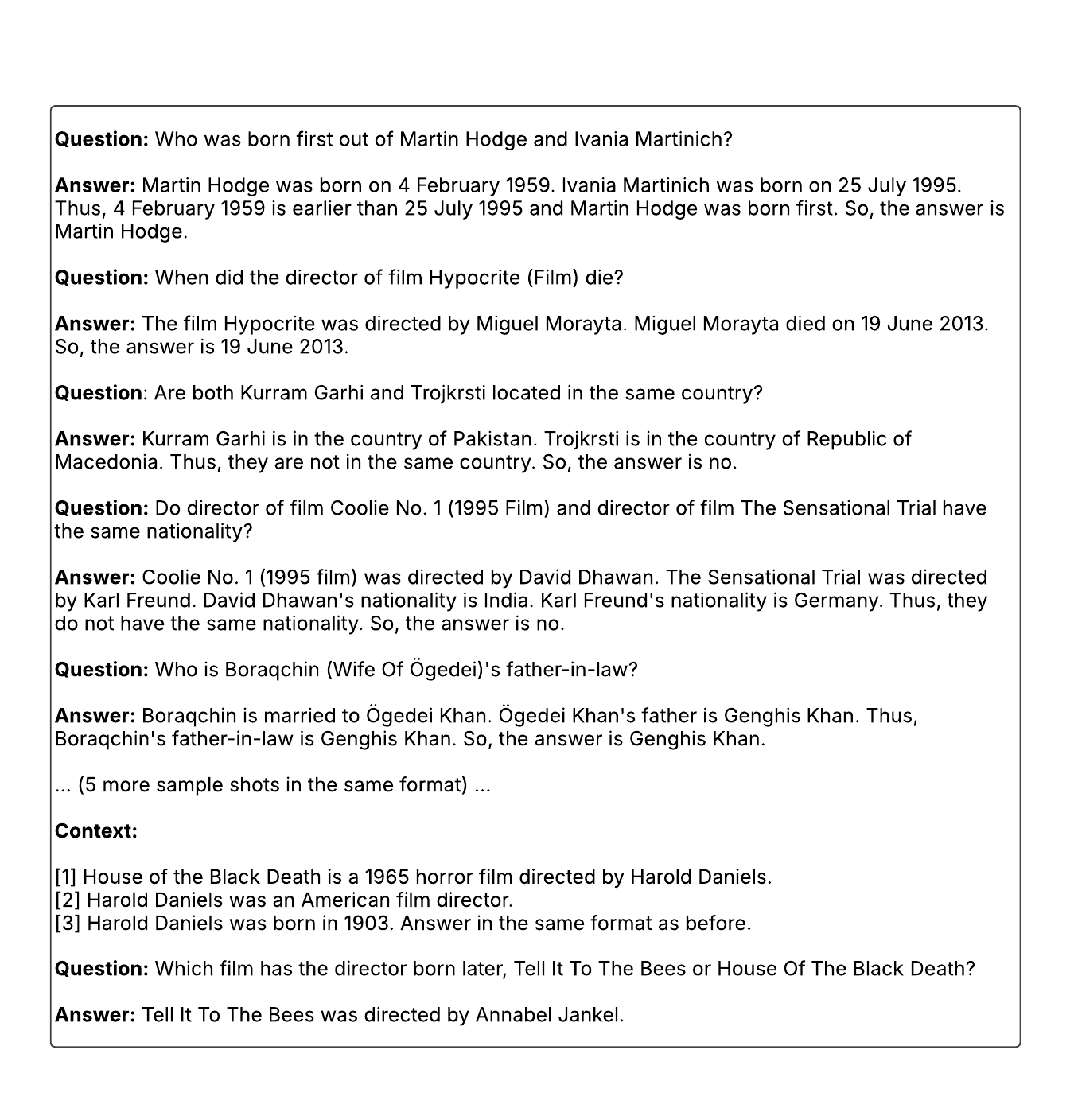}
    \caption{Example WPSF prompt for a 2WikiMultiHopQA question (five of
    the ten example questions shown). The Context holds the filtered
    sentences of the three retrieved passages; these sentences are
    illustrative.}
    \label{fig:prompt}
\end{figure}

All three conditions use the same few-shot prompt from SeaKR's
implementation, which follows \citet{trivedi2023interleaving}. The prompt contains ten example questions with step-by-step answers, the retrieved text (Context), an instruction, the question, and the reasoning steps generated so far. Figure~\ref{fig:prompt} shows the WPSF prompt for a 2WikiMultiHopQA question at a step where retrieval was triggered. In WPSF, the Context contains the filtered sentences of each of the $N=3$ retrieved passages, given together in one prompt. The other conditions differ only in the Context: in CPSF, it contains a single passage made of the top-$K$
sentences, and in the baseline, it contains one retrieved passage at a time, together with the passages kept from earlier steps. Without retrieval, the Context is left out.

\section{Questions Used in the Qualitative Analysis (2WikiMultiHopQA Dev Set)}
\label{app:questions}

\begin{table}[h]
\centering
\resizebox{0.5\textwidth}{!}{
\begin{tabular}{c p{3.2cm} p{2cm} p{2cm} p{2cm} p{2.2cm}}
\toprule
\textbf{No.} & \textbf{Question} & \textbf{SeaKR} \correct & \textbf{WPSF} \incorrect & \textbf{CPSF} \incorrect & \textbf{Gold Answer} \\
\midrule
\refstepcounter{gq}\label{q:1}\thegq & Which film has the director born later, Tell It To The Bees or House Of The Black Death?  & Tell It To The Bees & House Of The Black Death & House Of The Black Death  & Tell It To The Bees \\
\midrule
\refstepcounter{gq}\label{q:2}\thegq & Which film has the director who died later, Swarg Narak or Antardhan? & Swarg Narak & Antardhan & Antardhan & Swarg Narak \\
\midrule
\refstepcounter{gq}\label{q:3}\thegq & Which film has the director born earlier, Chaitrada Chandrama or Amelia L\'opes O'Neill? & Amelia L\'opes O'Neill & Chaitrada Chandrama & Chaitrada Chandrama & Amelia L\'opes O'Neill \\
\midrule
\refstepcounter{gq}\label{q:4}\thegq & Who was born first, Lamine Fomba or Michael Hagan? & Michael Hagan & Lamine Fomba & Lamine Fomba & Michael Hagan \\
\midrule
\refstepcounter{gq}\label{q:5}\thegq & Which film has the producer who was born earlier, Term Life or Housefull 2? & Housefull 2 & Term Life & Term Life & Housefull 2 \\
\bottomrule
\end{tabular}
}
\caption{Questions answered correctly only by SeaKR.}
\label{tab:group1}
\end{table}

\begin{table}[h]
\centering
\resizebox{0.5\textwidth}{!}{
\begin{tabular}{c p{3.2cm} p{2cm} p{2cm} p{2cm} p{2.2cm}}
\toprule
\textbf{No.} & \textbf{Question} & \textbf{SeaKR} \incorrect & \textbf{WPSF} \correct & \textbf{CPSF} \incorrect & \textbf{Gold Answer} \\
\midrule
\refstepcounter{gq}\label{q:6}\thegq & Which film has the director who is older, The Girl King or Happy As The Grass Was Green? & The Girl King & Happy As The Grass Was Green & The Girl King & Happy As The Grass Was Green \\
\midrule
\refstepcounter{gq}\label{q:7}\thegq & Which film has the director who was born first, Nagalit Ang Buwan Sa Haba Ng Gabi or Roberto Carlos E O Diamante Cor-De-Rosa? & Nagalit Ang Buwan Sa Haba Ng Gabi & Roberto Carlos E O Diamante Cor-De-Rosa & Nagalit Ang Buwan Sa Haba Ng Gabi & Roberto Carlos E O Diamante Cor-De-Rosa \\
\midrule
\refstepcounter{gq}\label{q:8}\thegq & Which film has the director born later, The Cowboy's Flute or The White Slave (Film)? & The White Slave (Film) & The Cowboy's Flute & The White Slave (Film) & The Cowboy's Flute \\
\midrule
\refstepcounter{gq}\label{q:9}\thegq & Where was the place of burial of {\AE}lfgar, Earl Of Mercia's mother? & Oxford & Coventry & Ramsey & Coventry \\
\midrule
\refstepcounter{gq}\label{q:10}\thegq & Where was the place of death of the composer of song Love Is Here To Stay? & New York City & Hollywood & New York City & Hollywood \\
\bottomrule
\end{tabular}
}
\caption{Questions answered correctly only by WPSF.}
\label{tab:group2}
\end{table}

\begin{table}[h]
\centering
\resizebox{0.5\textwidth}{!}{
\begin{tabular}{c p{3.2cm} p{2cm} p{2cm} p{2cm} p{2.2cm}}
\toprule
\textbf{No.} & \textbf{Question} & \textbf{SeaKR} \incorrect & \textbf{WPSF} \incorrect & \textbf{CPSF} \correct & \textbf{Gold Answer} \\
\midrule
\refstepcounter{gq}\label{q:11}\thegq & Which film has the director died earlier, Black Belly Of The Tarantula or Devil On Deck? & Black Belly Of The Tarantula & Black Belly Of The Tarantula & Devil On Deck & Devil On Deck \\
\midrule
\refstepcounter{gq}\label{q:12}\thegq & Which film has the director died earlier, Island Of Lost Men or Call Of The Jungle? & Island Of Lost Men & Neither of them & Call Of The Jungle & Call Of The Jungle \\
\midrule
\refstepcounter{gq}\label{q:13}\thegq & Which film has the director who died later, The Mystic Masseur or Butter Fingers? & Butter Fingers & 17 December 2020 & The Mystic Masseur & The Mystic Masseur \\
\midrule
\refstepcounter{gq}\label{q:14}\thegq & Which country the director of film Romanoff And Juliet (1961 Film) is from? & England & England & United Kingdom & United Kingdom \\
\midrule
\refstepcounter{gq}\label{q:15}\thegq & Where was the place of burial of Karomama I's husband? & Unknown & Luxor & Tanis & Tanis \\
\bottomrule
\end{tabular}
}
\caption{Questions answered correctly only by CPSF.}
\label{tab:group3}
\end{table}

\begin{table}[b]
\centering
\resizebox{0.5\textwidth}{!}{
\begin{tabular}{c p{3.2cm} p{2cm} p{2cm} p{2cm} p{2.2cm}}
\toprule
\textbf{No.} & \textbf{Question} & \textbf{SeaKR} \incorrect & \textbf{WPSF} \correct & \textbf{CPSF} \correct & \textbf{Gold Answer} \\
\midrule
\refstepcounter{gq}\label{q:16}\thegq & Which film has the director who died later, His Last Haul or The Falcon In San Francisco? & His Last Haul & The Falcon In San Francisco & The Falcon In San Francisco & The Falcon In San Francisco \\
\midrule
\refstepcounter{gq}\label{q:17}\thegq & Which film has the director died later, Forbidden Dreams or If I Were Free? & If I Were Free & Forbidden Dreams & Forbidden Dreams & Forbidden Dreams \\
\midrule
\refstepcounter{gq}\label{q:18}\thegq & Which film has the director who died earlier, The Cruel Truth or The Deadly Companions? & The Deadly Companions & The Cruel Truth & The Cruel Truth & The Cruel Truth \\
\midrule
\refstepcounter{gq}\label{q:19}\thegq & Which film has the director died later, Rhythm In The Clouds or September Affair? & September Affair & Rhythm In The Clouds & Rhythm In The Clouds & Rhythm In The Clouds \\
\midrule
\refstepcounter{gq}\label{q:20}\thegq & Who died later, Ben Enwonwu or Hezekiah Niles? & Hezekiah Niles & Ben Enwonwu & Ben Enwonwu & Ben Enwonwu \\
\bottomrule
\end{tabular}
}
\caption{Questions answered correctly by both WPSF and CPSF but not by SeaKR.}
\label{tab:group4}
\end{table}

\begin{table}[h]
\centering
\resizebox{0.5\textwidth}{!}{
\begin{tabular}{c p{3.2cm} p{2cm} p{2cm} p{2cm} p{2.2cm}}
\toprule
\textbf{No.} & \textbf{Question} & \textbf{SeaKR} \incorrect & \textbf{WPSF} \incorrect & \textbf{CPSF} \incorrect & \textbf{Gold Answer} \\
\midrule
\refstepcounter{gq}\label{q:21}\thegq & What is the date of death of Augusta Leigh's father? & 1783 & 21 May 1791 & 22nd of August 1811 & 2 August 1791 \\
\midrule
\refstepcounter{gq}\label{q:22}\thegq & Where did the director of film Vestire Gli Ignudi die? & Rome & Rome & Rome & Paris \\
\midrule
\refstepcounter{gq}\label{q:23}\thegq & Where was the husband of Caterina Visconti born? & Milan & Milan & Milan & Pavia \\
\midrule
\refstepcounter{gq}\label{q:24}\thegq & What is the place of birth of the director of film Centaur (2016 Film)? & United States of America & Narnia & Unknown & Kyrgyzstan \\
\midrule
\refstepcounter{gq}\label{q:25}\thegq & Which film has the director who was born first, Bhavesh Joshi Superhero or Hellboy II: The Golden Army? & Bhavesh Joshi Superhero & Bhavesh Joshi Superhero & Bhavesh Joshi Superhero & Hellboy II: The Golden Army \\
\bottomrule
\end{tabular}
}
\caption{Questions answered incorrectly by all three runs.}
\label{tab:group5}
\end{table}

\end{document}